\documentclass[twocolumn,amsmath,trackchanges]{aastex702}
\hypersetup{linkcolor=red,citecolor=blue,filecolor=cyan,urlcolor=magenta}

\begin{document}

\title{A proton-synchrotron interpretation of the TeV excess in PG 1553+113}

\author[orcid=0000-0002-2585-442X, sname='Cheng']{Ji-Gui Cheng} 
\affiliation{School of Physics and Electronics, Hunan University of Science and Technology, Xiangtan, Hunan 411201, China}
\affiliation{Hunan Provincial Key Laboratory of Intelligent Sensors and Advanced Sensor Materials, Hunan University of Science and Technology, Xiangtan 411201, China}
\email[show]{cheng-jg@hnust.edu.cn}

\author[orcid=0000-0003-4639-5397,sname='Le']{Le Zou}
\affiliation{Department of Physics, Xiangtan University, Xiangtan, Hunan 411105, People's Republic of China}
\affiliation{Key Laboratory of Stars and Interstellar Medium, Xiangtan University, Xiangtan, Hunan 411105, China}
\email{zoule@xtu.edu.cn}

\begin{abstract}
The spectral energy distribution (SED) of the TeV-selected BL Lac object PG~1553+113  exhibits a hard TeV $\gamma$-ray component after correcting for extragalactic background light (EBL) absorption. This component exceeds the prediction of a single-zone leptonic model, and its physical origin remains unclear. We investigate whether the TeV excess can be explained within a hadronic scenario. To this end, we construct a two-zone leptohadronic model, in which leptonic radiation processes dominate the first emission zone and reproduce the double-peaked structure of the SED, while proton synchrotron emission from the second zone accounts for the TeV excess. We show that the SED can be well reproduced within this scenario. In particular, the TeV excess is explained by synchrotron radiation from protons narrowly distributed around a characteristic energy. By equating the diffusive shock acceleration and proton synchrotron cooling timescales, our best-fit results suggest a characteristic proton energy of $\sim10$~EeV. This result indicates that, if the proposed scenario can be realized, the relativistic jet of PG~1553+113 may accelerate protons to the ultra-high-energy regime. The corresponding proton power is $P_{\rm p}\simeq6.2\times10^{42}$~erg~s$^{-1}$, alleviating the severe proton power requirements commonly encountered in one-zone p$\gamma$ models and remaining well below the Eddington luminosity of a typical supermassive black hole. We also identify a tentative spectral feature around $36$~GeV with a local significance of $\sim3.2\sigma$, although its origin remains uncertain.
\end{abstract}


\section{Introduction}
\label{sec:intro}
BL Lacertae objects (BL Lacs) are a subclass of blazars whose relativistic jets are closely aligned with our line of sight \citep{1995PASP..107..803U}. They are characterized by predominantly non-thermal emission and weak or absent optical emission lines. Their broadband spectral energy distributions (SEDs) typically exhibit a double-peaked structure that is commonly interpreted within a single-zone leptonic framework. The low-energy peak, extending from infrared to X-ray bands, is attributed to synchrotron radiation from electrons accelerated in the relativistic jet, while the high-energy peak in the MeV--GeV gamma-ray band is generally attributed to the synchrotron self-Compton (SSC) process (e.g., \citealt{1992ApJ...397L...5M,1996MNRAS.280...67G,2012ApJ...752..157Z}). A subset of BL Lacs, referred to here as TeV-selected BL Lacs, have also been detected at the very-high-energy (VHE; $0.1 < E_{\rm \gamma} < 100$ TeV) band. Despite the attenuation of VHE photons by the extragalactic background light (EBL) via pair production \citep{1966PhRvL..16..252G}, observations of these sources provide valuable constraints on particle acceleration and radiation processes under extreme conditions.

The physical origin of the VHE emission from TeV-selected BL Lacs remains under debate. In addition to leptonic radiation processes, hadronic processes have long been proposed as viable mechanisms for generating very energetic photons. In hadronic scenarios, relativistic protons can radiate directly through synchrotron process \citep{2000NewA....5..377A,2003APh....18..593M}, or produce photons and other secondary particles, including neutrinos, via proton-photon (p$\gamma$) and proton-proton (pp) interactions \citep{1992A&A...253L..21M,2003ApJ...586...79A,2008PhRvD..78c4013K,2014ApJ...783..100K}. Given that TeV-selected BL Lacs are potential accelerators of ultra-high-energy cosmic rays and possible sources of astrophysical neutrinos, hadronic processes have attracted considerable attention as alternative explanations for the observed VHE emission (e.g., \citealt{2013ApJ...768...54B,2015MNRAS.448..910C,2022PhRvD.106j3021X}).

The TeV excesses that appear in the intrinsic SEDs, i.e., SEDs corrected for EBL absorption, of several TeV-selected BL Lacs are of particular interest. The TeV excess refers to a VHE spectral component that exceed the predictions of a standard single-zone SSC model, implying the presence of an additional radiative component. In a hadronic scenario, the TeV excess can be explained by the contribution from p$\gamma$ interactions, i.e., protons are co-accelerated with electrons in same emission zone and target photons are provided by the electron synchrotron process \citep{2014ApJ...783..108C,2022ApJ...925L..19C}. The caveat of such one-zone leptohadronic models is that they often requires an extremely large proton power exceeding the Eddington luminosity by $\gtrsim 4$ orders of magnitude due to the low radiative efficiency, posing a serious challenge to our current understanding of jet formation and energy extraction mechanisms \citep{2015MNRAS.450L..21Z}. A two-zone leptohadronic model may help alleviate the super-Eddington requirement. For instance, relativistic protons can interact with an abundant low energy photons associated with an advection-dominated accretion flow (ADAF), thereby enhancing the efficiency of p$\gamma$ interactions \citep{2025ApJ...995...38L}. Alternatively, leptohadronic models invoking pp interactions are also expected to reproduce the TeV excess without requiring a super-Eddington proton power or introducing an additional emission zone (e.g., \citealt{2025ApJ...990..170X}). 
     
PG~1553+113 is one of the brightest TeV-selected BL Lacs and has been extensively observed in the gamma-ray band. Its redshift is estimated to lie in the range $0.413 < z < 0.56$ \citep{2010ApJ...720..976D,2016ApJ...817..111D}, placing it among the most distant BL Lacs detected at TeV energies. After correcting for EBL absorption, the intrinsic SED of PG~1553+113 exhibits an exceptionally hard VHE spectrum extending up to $\sim$1~TeV without clear evidence of a cutoff. In this paper, we investigate the possible radiation mechanisms responsible for the TeV excess. The paper is organized as follows. We present the quasi-simultaneous observations and the Fermi-LAT data reduction in Section~\ref{sec:data}. The leptohadronic model is described in Section~\ref{sec:model}. Our model fitting strategies and results are listed in Section~\ref{sec:fit&result}. We discuss and summarize our results in Section~\ref{sec:discussion} and Section~\ref{sec:summary}, respectively. Throughout the paper, a $\Lambda$CDM cosmological model with parameters from \cite{2020A&A...641A...6P} is adopted to calculate the luminosity distance.

\section{PG~1553+113 observations and data reduction}
\label{sec:data}
The quasi-simultaneous SED data of PG~1553+113 are adopted from \citet{2010ApJ...708.1310A}, comprising observations obtained in July 2006 with KVA, \textit{Suzaku}, H.E.S.S., and MAGIC. PG~1553+113 was not detected by \textit{EGRET}, leaving the MeV--GeV band unconstrained in the SED. To fill this gap, \citet{2010ApJ...708.1310A} analyzed Fermi-LAT data collected between August 2008 and February 2009, and found that the resulting spectrum was consistent with the SSC model prediction used to fit the quasi-simultaneous SED. In addition, a variability analysis of PG~1553+113 revealed a possible periodic modulation in the Fermi-LAT light curve with a period of $\sim$2.18 yr \citep{2015ApJ...813L..41A}. This may suggest that the spectrum in the 2008--2009 interval may be representative of that in July 2006. We therefore include the spectrum into the quasi-simultaneous SED. 

\begin{figure}[h!]
    \centering
    \includegraphics[width=\hsize]{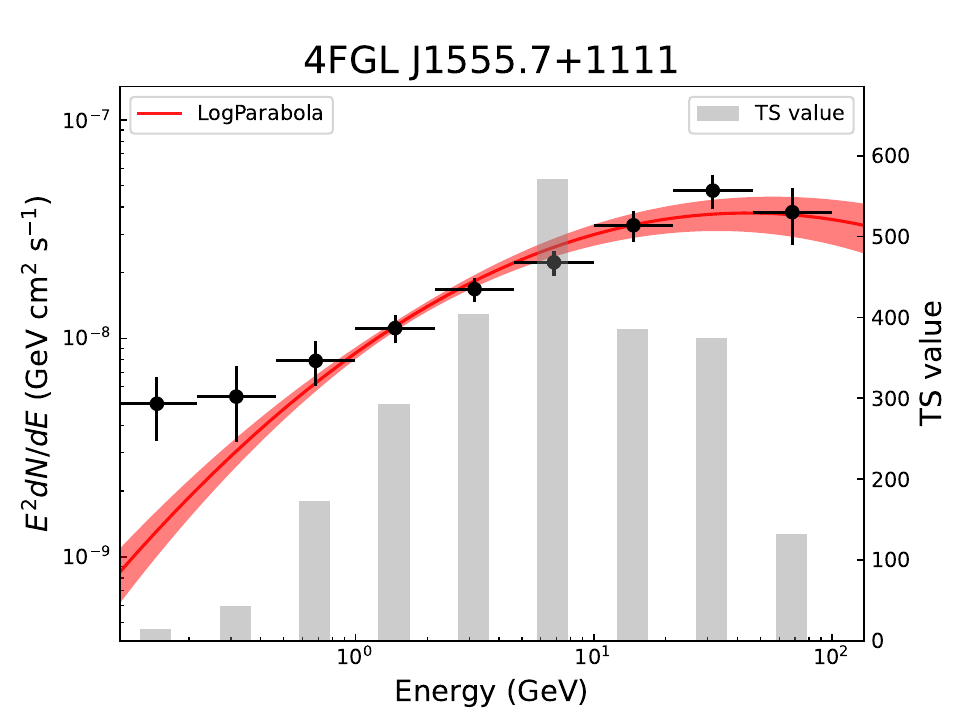}
    \caption{Fermi-LAT spectrum of PG 1553+113 obtained over the MET interval $239557414$--$256966310$. The red curve represents the best-fit log-parabola spectrum obtained from the global likelihood analysis. The gray bars indicate the TS values in individual energy bins.}  
    \label{fig:fdata}
\end{figure}

Since the Fermi-LAT data and the instrument response functions (IRFs) have been updated to P8R3\footnote{\url{https://fermi.gsfc.nasa.gov/ssc/data/analysis/documentation/Cicerone/Cicerone_Data/LAT_DP.html}}, we reanalyzed the Fermi-LAT observations of PG~1553+113. The selected time interval is the same as that adopted in \citet{2010ApJ...708.1310A}, corresponding to Mission Elapsed Times (MET) $239557414$--$256966310$. Events were selected in the energy range of $0.1$--$100$~GeV using the {\tt SOURCE} event class. We perform a standard unbinned maximum-likelihood analysis to obtain the global spectral fit. We generate the {\tt xml} source model file using the Python {\it LATSourceModel} module. The file contain spectral models of sources within a $10^\circ$ radius around PG~1553+113, the Galactic diffuse emission from {\tt gll\_iem\_v07.fits}, and the extragalactic isotropic diffuse emission from {\tt iso\_P8R3\_SOURCE\_V3\_v1.txt}. According to the 4FGL-DR4 catalog, the spectrum of PG~1553+113 is described by a log-parabola (LP) function, 
\begin{equation}
    \label{eq:lp}
    \frac{{\rm d} N}{{\rm d} E} = N_{0} \left( \frac{E}{E_{\rm b}} \right)^{-\left[ \alpha + \beta {\rm ln}(E/E_{\rm b}) \right]}.
\end{equation}
In deriving the SED data points, we divide the LAT data into nine energy bins and perform the same likelihood analysis in each bin. During the process, the LP function was replaced by a simple power-law function to estimate the flux. The resulting global fit and the derived SED data points are shown in Figure~\ref{fig:fdata}. 
    
The Fermi spectral data are combined with the quasi-simultaneous observations to construct the broadband SED. We adopt an EBL model of \cite{2010ApJ...712..238F} to derive the intrinsic SED with an assumed redshift of $0.433$ \citep{2022MNRAS.509.4330D}. As shown in Figure~\ref{fig:sed}, a significant spectral hardening is appear in the intrinsic SED at TeV energies and no obvious spectral cutoff can be observed. This hardening can be recognized as a TeV excess. 

\section{The two-zone leptohadronic model}
\label{sec:model}
We adopt a simple jet geometry in which the emission regions are modeled as two physically independent, homogeneous spherical zones embedded within the relativistic jet. The two zones are characterized by different comoving radii $R_1'$ and $R_2'$, magnetic field strengths $B_1'$ and $B_2'$, and Doppler factors $D_1$ and $D_2$. For an emission region moving at a small angle to the line of sight, the Doppler factor is given by $D = [\Gamma(1 - \beta \cos\theta)]^{-1} \approx \Gamma$, where $\Gamma$ is the bulk Lorentz factor of the emitting region. We expect that the leptonic radiation processes, i.e., electron synchrotron and SSC processes, dominate the first zone, reproducing the double-peaked SED feature at photon energies below $\sim 100$~GeV, proton synchrotron emission dominates the second zone and accounts for the TeV excess. In the present model, we neglect the external Compton (EC) contribution to the high-energy emission. This assumption is motivated by the observational fact that BL Lac objects generally exhibit weak or absent optical emission lines, suggesting relatively weak external radiation fields associated with the accretion disk and broad-line region. Under such conditions, synchrotron photons produced within the jet are expected to provide the dominant seed photon field for inverse Compton scattering. Nevertheless, a contribution from EC emission cannot be ruled out, particularly if additional external photon fields are present in the vicinity of the emission region. Given that the properties and energy densities of these external photon fields are poorly constrained for PG 1553+113, we adopt the SSC framework as a simplified description of the leptonic component.
    
The synchrotron radiation is calculated under the assumption that electrons or protons  are isotropically distributed in the emission region in a randomly oriented magnetic field. The synchrotron flux is given by (e.g., \citealt{2008ApJ...686..181F})
\begin{equation}
    F(E) = \frac{D^{4}}{4 \pi d_{\rm L}^{2}} \frac{\sqrt{3} E^{'} e^{3} B^{'}}{h} \int_{\gamma_{\rm min}^{'}}^{\gamma_{\rm max}^{'}} V^{'} n^{'}(\gamma^{'}) R(x) {\rm d}\gamma^{'},
\end{equation}
where $E = D E^{'} / (1 + z)$ is the photon energy in the observer's frame, $e$ is the elementary charge, $h$ is the Planck constant, $V^{'}$ is the comoving volume of the emission region, $\gamma^{'}$ is the particle Lorentz factor, and $n^{'}$ is the particle number density. The function $R(x)$ determines the spectral shape and its calculation is described in detail by \citep{1986A&A...164L..16C}. For the SSC emission, we adopt analytical approximations \citep{2014ApJ...783..100K} to calculate the emission in order to reduce the computational cost. We also account for internal $\gamma\gamma$ absorption of high-energy SSC photons by synchrotron photons \citep{2008ApJ...686..181F}.
    
In the first zone, following previous studies (e.g., \citealt{2012ApJ...752..157Z}), we assume the accelerated electrons follow a broken-power-law distribution in the comoving frame, 
\begin{equation}
    n_{\rm e}^{'}(\gamma_{\rm e}^{'}) = n_{\rm 0, e}^{'}\left\{\begin{matrix}
        \gamma_{\rm e}^{'-\alpha_{1}} & \gamma_{\rm e, min}^{'} \leqslant \gamma_{\rm e}^{'} < \gamma_{\rm e, b}^{'},\\
        \gamma_{\rm e, b}^{'\alpha_{2} - \alpha_{1}} \gamma_{\rm e}^{'-\alpha_{2}} & \gamma_{\rm e, b}^{'} \leqslant \gamma_{\rm e}^{'} \leqslant \gamma_{\rm e, max}^{'}.
    \end{matrix}\right.
\end{equation}
    
For the proton synchrotron emission in the second zone, we adopt a monochromatic proton distribution
\begin{equation}
    n_{\rm p}^{'}(\gamma_{\rm p}^{'}) = n_{\rm 0, p}^{'} \delta(\gamma_{\rm p}^{'} - \gamma_{\rm p, c}^{'}),
\end{equation}
where $\gamma_{\rm p, c}^{'}$ denote a characteristic proton Lorentz factor. Although the physical realization of such a distribution is challenging, this assumption is motivated by the need for a sufficiently narrow synchrotron spectrum to reproduce the sharp spectral rise of the TeV excess. One possible mechanism for producing such a proton distribution is through the pile-up process. 

Assuming that proton cooling is dominated by the synchrotron looses, the synchrotron cooling timescale can be estimated as \citep{1996ApJ...463..555I}
\begin{equation}
    t_{\rm p, cooling, syn}^{'} = \frac{3 m_{\rm e} c}{4 \sigma_{\rm T} \gamma_{\rm p}^{'} U_{\rm B}^{'}} \left(\frac{m_{\rm p}}{m_{\rm e}}\right)^{3},
    \label{eq:cooling_syn}
\end{equation}
in which $U_{B}^{'} = B_{\rm 2}^{'2} / 8 \pi$ is the magnetic energy density. The diffusive shock acceleration timescale is given by \citep{2004PASA...21....1P,2007Ap&SS.309..119R}
\begin{equation}
    t_{\rm p, acc}^{'} \approx \frac{20}{3}\eta\frac{\gamma_{\rm p}^{'} m_{\rm p} c}{e B_{2}^{'}}, 
    \label{eq:acc}
\end{equation}
where $\eta = \lambda^{'} / r_{\rm L}^{'}$ is the ratio of the particle scattering mean free path $\lambda^{'}$ to its Larmor radius $r_{\rm L}^{'}$, which can be approximately related to ratio of the energy density of the mean magnetic field to that of magnetic turbulence at the relevant resonant scales. Under these conditions, protons with energies below the equilibrium energy cool inefficiently while continuing to be accelerated, causing particles to accumulate around a characteristic energy and forming a narrow pile-up distribution. In this scenario, the characteristic proton energy and the physical parameters of the emission region can be constrained prior to the SED fitting by balancing the acceleration and radiative cooling timescales, as described in the next section.

\section{Fitting strategy and results}
\label{sec:fit&result}
We use a Markov chain Monte Carlo (MCMC) method to constrain the physical parameters of the two-zone leptohadronic model. We adopt uniform priors for all free parameters during the fitting procedure. The prior ranges and best-fit parameter values are summarized in Table~\ref{tab:mcmc}.

Our fitting strategy for the leptonic component is relatively straightforward. The radio-to-X-ray data are expected to provide strong constraints on both the electron energy distribution and the physical properties of the emission region. In particular, the synchrotron peak energy is closely related to the characteristic synchrotron frequency of electrons at the break energy, $E_{\rm peak, syn, e}^{'} \sim h \nu_{\rm c}^{'} = 3 h \gamma_{\rm e,b}^{'2} e B_{\rm 1}^{'} / 4 \pi m_{\rm e} c$, while the pronounced decline in flux at the high-energy end of the X-ray spectrum provides a constraint on the maximum electron energy. We therefore adopt relatively broad parameter ranges in the MCMC fitting, allowing the parameter space to be explored over a broad range.

For the proton synchrotron component in the second emission zone, we first determine the characteristic magnetic field by equating the synchrotron cooling and acceleration timescales (Equation~\ref{eq:cooling_syn} and \ref{eq:acc}), which yields the scaling relation $B_{2}^{'} \propto 1/\gamma_{\rm p,c}^{'2}$. We therefore set the characteristic proton Lorentz factor $\gamma_{\rm p,c}^{'}$ as a free parameter, from which the magnetic field strength is derived. In Equation~\ref{eq:acc}, we adopt $\eta = 1$ corresponding to the Bohm diffusion limit. In general, $\eta$ characterizes the efficiency of particle scattering by magnetic turbulence and values of $\sim 10$–$100$ (e.g., \citealt{1983A&A...125..249L}). The Bohm-like diffusion may be approached in the presence of strong magnetic turbulence with $\delta B^{'} / B^{'} \sim 1$ \citep{2017MNRAS.464.4875B}. Given that $E_{\rm peak,syn,p}^{'} \propto \gamma_{\rm p,c}^{'2} B_{2}^{'}$, the resulting proton synchrotron peak energy is approximately fixed at $E_{\rm peak,syn,p}^{'} \simeq 65.1$~GeV. Since no clear spectral peak is observed in the VHE data of the intrinsic SED and the highest-energy data point reaches $1.124$~TeV, those observations place a lower limit on the Doppler factor of the second emission region. Requiring $D_{2} E_{\rm peak,syn,p}^{'} (1+z)^{-1} \gtrsim 1.124$~TeV gives $D_{2} \gtrsim 24.75$. Under the assumption that proton cooling is dominated by synchrotron losses, the emission region size is taken to be an order of magnitude larger than the proton Larmor radius, i.e. $R_{2}^{'} = 10 R_{\rm L}^{'}$, to ensure that the escaping timescale is larger than the synchrotron cooling time scale. Finally, the allowed range of $\gamma_{\rm p,c}^{'}$ is constrained as follows. The lower bound is obtained by requiring that the magnetic field does not exceed $100$~G. The upper bound is set by requiring that the proton Larmor radius remains below $10^{16}$~cm, which is consistent with potential intraday variability timescales $\Delta t_{2} \approx R_{2}^{'} (1 + z) c^{-1} D_{2}^{-1}$ inferred from observations.
    
Interestingly, the SED data exhibits a tentative spectral bump around $36$~GeV which  appears too narrow to be explained by commonly invoked radiative processes. Instead, we model this feature using an eplogpar model which is a strongly curved log-parabola function of the form given in Equation~\ref{eq:lp} (EP, \citealt{2020A&A...637A..86M}). By introducing the empirical function, the quality of the fit improves with $TS = 2(\ln{L_{\rm}} - \ln{L_{\rm w/o EP})}$, corresponding to an estimated local significance of $\sim 3.2\sigma$.

\begin{table}[h!]
\caption{MCMC parameter configurations and results}
\label{tab:mcmc}
\centering
\begin{tabular}{lcc}
    \hline\hline
    & boundary & value$^{\rm a}$ \\
    \hline
    First Emission Zone & & \\
    $\Delta t_{1}$~$^{\rm b}$ $\sim$ (h) & $(0.1, 24)$ & $18.43^{+3.04}_{-2.53}$\\[5pt]
    $D_{1}$ & $(1, 100)$ & $67.61^{+1.90}_{-2.10}$\\[5pt]
    $B_{1}$ $\sim$ (G)& $(0.001, 100)$ & $0.03^{+0.01}_{-0.01}$\\[5pt]
    $\log_{10}(\gamma_{\rm e,min})$ & $(1, 4)$ & $1.93^{+1.42}_{-1.41}$\\[5pt]
    $\log_{10}(\gamma_{\rm e,max})$ & $(4, 10)$ & $5.98^{+0.04}_{-0.05}$\\[5pt]
    $\log_{10}(\gamma_{\rm e,b})$ & $(0, 10)$ & $4.38^{+0.06}_{-0.06}$\\[5pt]
    $\alpha_{1}$ & $(1, 5)$ & $1.30^{+0.30}_{-0.19}$\\[5pt]
    $\alpha_{2}$ & $(1, 9)$ & $3.77^{+0.08}_{-0.08}$\\[5pt]
    $\log_{10}(n_{\rm 0, e})$ $\sim$ (cm$^{-3}$) & $(-5, 5)$ & $-0.83^{+1.22}_{-0.76}$\\[5pt]
    \hline
    Second Emission Zone & & \\
    $R_{2}$ $\sim$ (cm) & -- & $4.24\times10^{16}$\\[5pt]
    $D_{2}$ & $(24.75, 100)$ & $53.30^{+1.44}_{-1.25}$\\[5pt]
    $B_{2}$ $\sim$ (G) & -- & $52.94$\\[5pt]
    $\log_{10}(\gamma_{\rm p})$ & $(9.92, 10.18)$ & $10.06^{+0.09}_{-0.10}$\\[5pt]
    $\log_{10}(n_{\rm 0, p})$ $\sim$ (cm$^{-3}$) & $(-20, 10)$ & $-12.12^{+0.72}_{-0.59}$\\[5pt]
    \hline
    EP component & & \\
    $\log_{10}(N_{\rm 0, EP})$ $\sim$ (cm$^{-2}$ s$^{-1}$ eV$^{-1}$) & $(-20, 5)$ & $-9.00^{+0.26}_{-0.37}$\\[5pt] 
    $E_{\rm b, EP}$ $\sim$ (GeV) & $(1, 1000)$ & $51.57^{+6.12}_{-5.84}$\\[5pt] 
    $\alpha_{\rm EP}$ & $(0, 5)$ & $1.99^{+1.09}_{-1.01}$\\[5pt]
    $\beta_{\rm EP}$ & $(0, 5)$ & $1.57^{+1.54}_{-0.79}$\\[5pt]
    \hline
    \hline
\end{tabular}
\tablecomments{All the physical parameters, except for $\Delta t_{1}$, $D_{1}$, and $D_{2}$, in the table are in the comoving frame and we suppress the superscript for clarity. \\
a. The MCMC fitting results of free parameters are shown with 1-$\sigma$ confidence level range. \\
b. $\Delta t_{1}$ denotes the gamma-ray variability timescale, which is related to the comoving radius of the first emission zone through $R_{1}^{'} \approx c D_{1} \Delta t_{1} / (1 + z)$}
\end{table}
    
\begin{figure}[h!]
    \centering
    \includegraphics[width=\hsize]{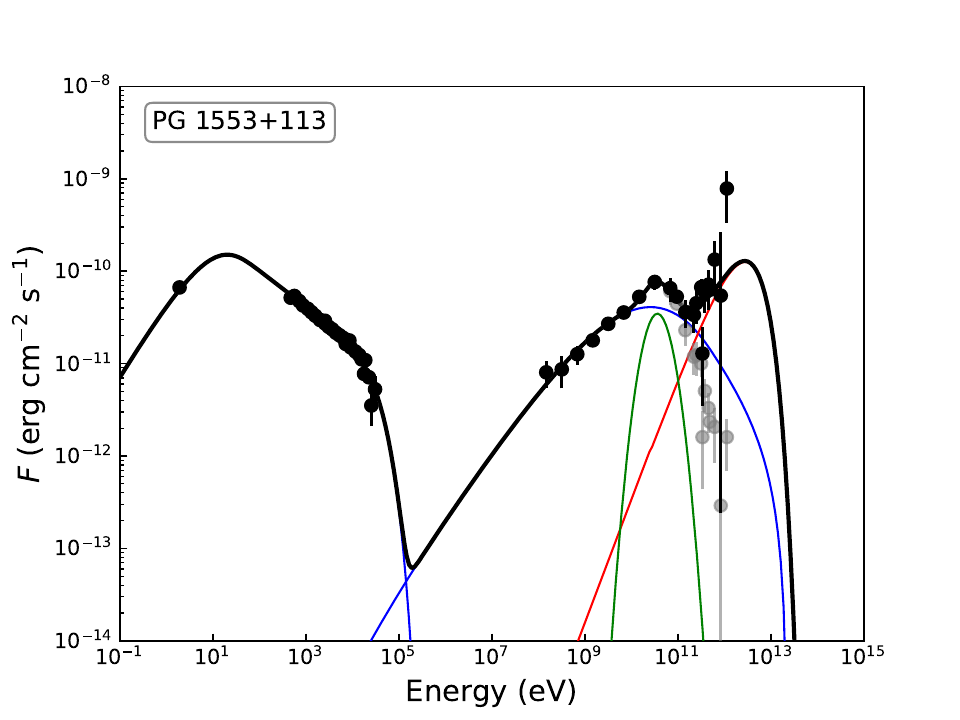}
    \caption{Broadband SED of PG 1553+113 and the corresponding best-fit two-zone leptohadronic model. The gray and black data points represent the observed and intrinsic SEDs, respectively, with the latter corrected for EBL absorption using the model of \cite{2008ApJ...686..181F}. The blue curves represent the electron synchrotron and SSC emission from the first emission zone, the red curve represents the proton synchrotron emission from the second zone, and the green curve represents the additional EP component. The black curve represents the total modeled emission.}  
    \label{fig:sed}
\end{figure}
    
\begin{figure}[h!]
    \centering
    \includegraphics[width=\hsize]{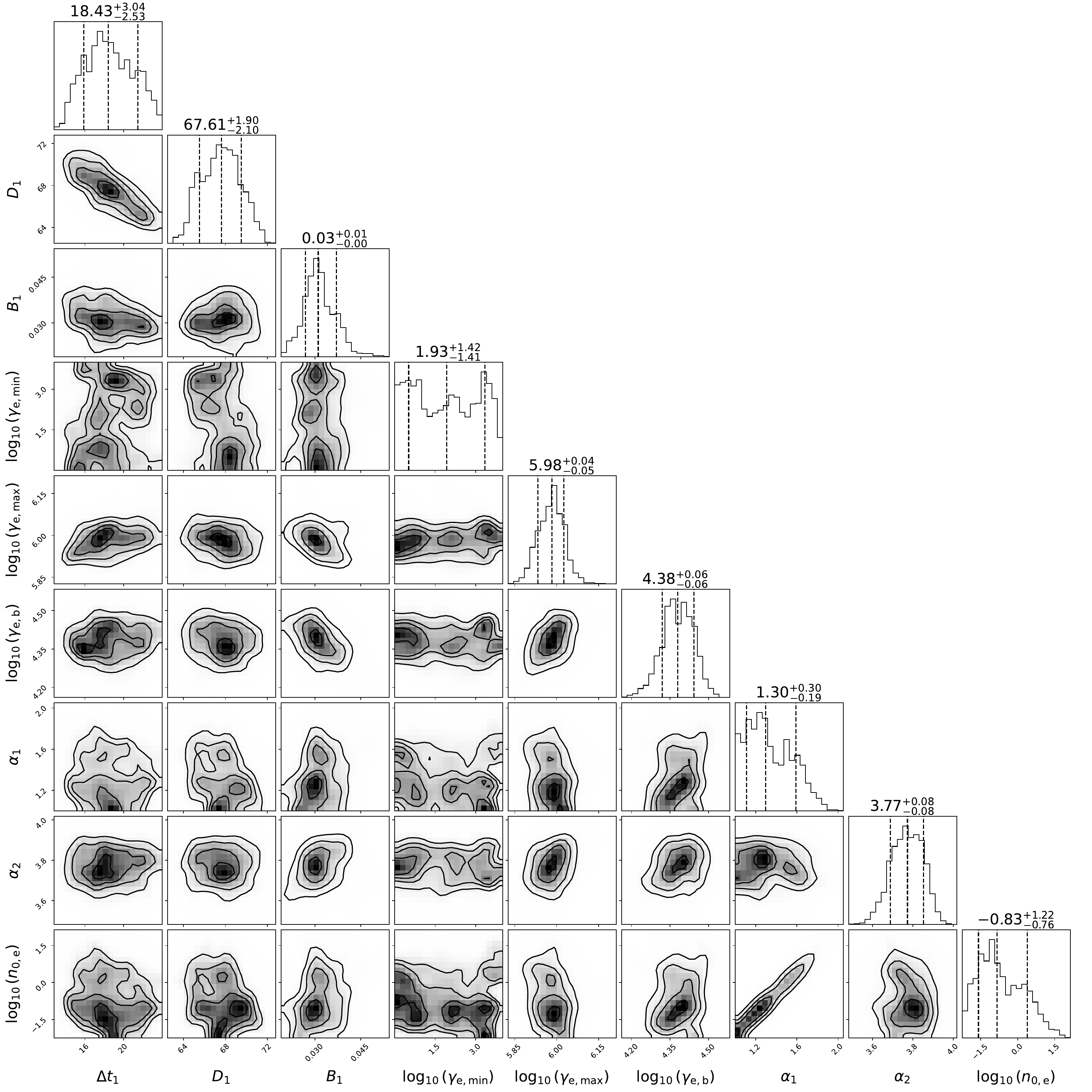}
    \caption{Corner plot showing the posterior distributions of the model parameters of the first emission zone obtained from the MCMC analysis.}
    \label{fig:mcmc_1}
\end{figure}

\begin{figure}[h!]
    \centering
    \includegraphics[width=0.45\linewidth]{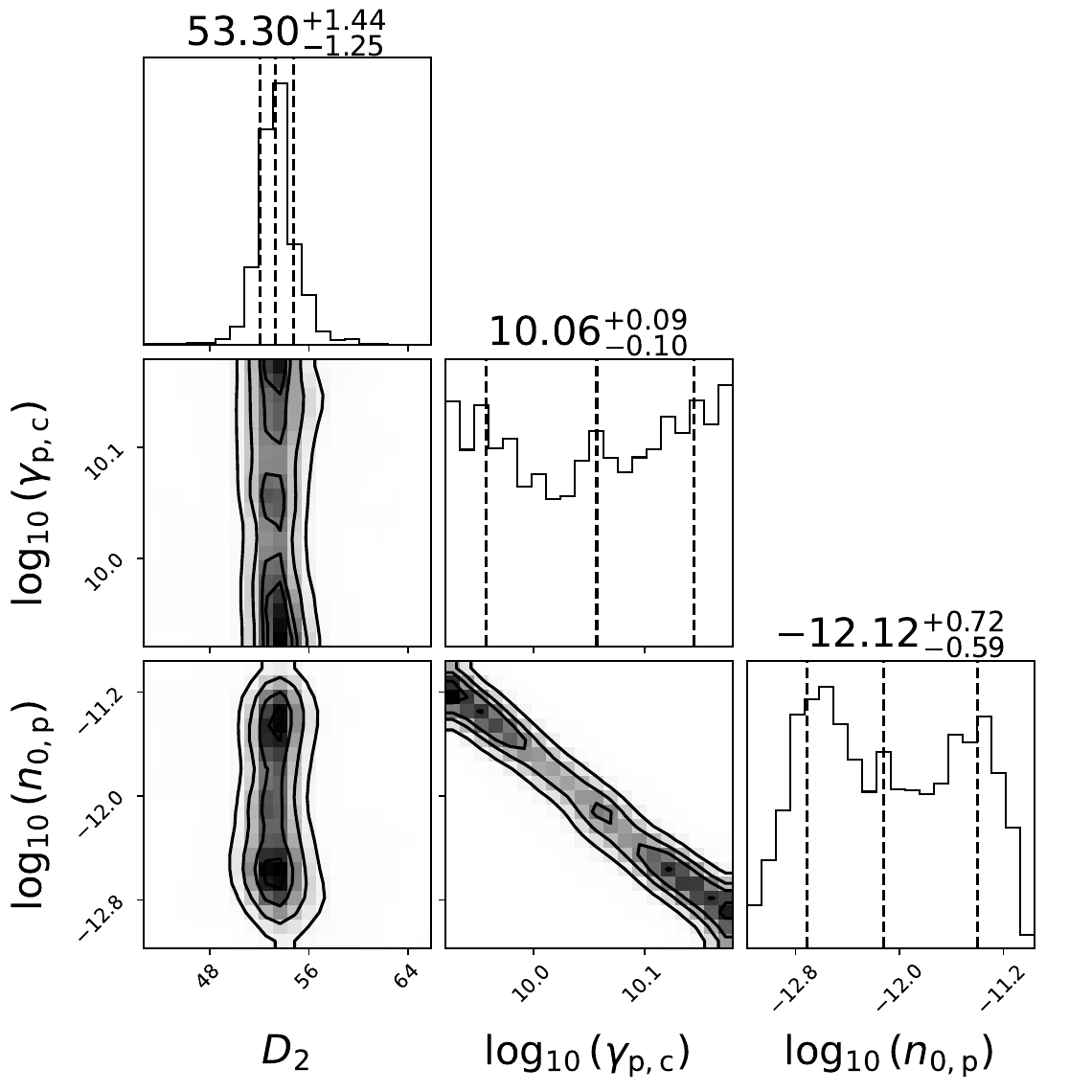}
    \includegraphics[width=0.45\linewidth]{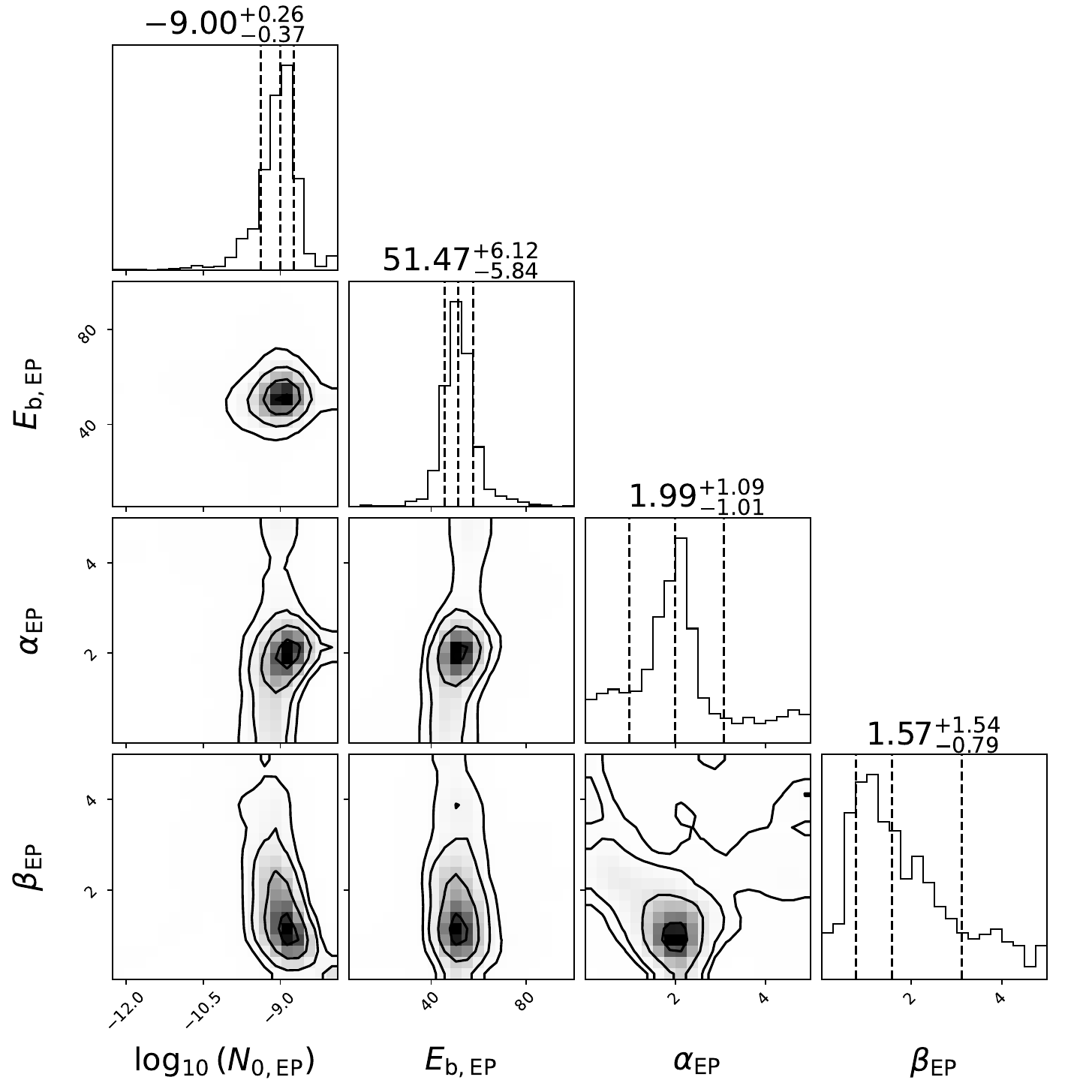}
    \caption{Corner plots showing the posterior distributions of the model parameters obtained from the MCMC analysis. Left: parameters of the second emission zone. Right: parameters of the EP component.}
    \label{fig:mcmc_2&3}
\end{figure}

The best-fit SED and the MCMC corner plots are presented in Figure~\ref{fig:sed}, \ref{fig:mcmc_1}, \ref{fig:mcmc_2&3}, respectively. As expected, most parameters associated with the leptonic component are well constrained, except for the minimum electron Lorentz factor, which remains poorly determined due to the lack of low-energy quasi-simultaneous observations. One notable feature is that the derived Doppler factor is larger than those reported in previous studies (e.g., \citealt{2012ApJ...752..157Z}). This discrepancy may be related to the inclusion of the EP component in our model to explain the tentative spectral bump. We further examine this possibility by performing additional SED fitting without the EP component, as discussed in Section~\ref{subsec:w/0_EP}.

In contrast, several parameters associated with the proton synchrotron component remain poorly constrained. This is primarily because the proton synchrotron peak energy, as well as the characteristic proton energy, cannot be directly determined from the SED data. Furthermore, since the emission-region size is coupled to the proton energy through the synchrotron cooling and acceleration constraints, and is degenerate with the proton normalization $n_{\rm 0,p}^{'}$, the latter is also weakly constrained. Nevertheless, the parameters of the EP component converge relatively well, as shown in the right panel of Figure~\ref{fig:mcmc_2&3}.

For the best-fit model, the estimated electron and proton powers are $1.1 \times 10^{45}$~erg~s$^{-1}$ and $6.2 \times 10^{42}$~erg~s$^{-1}$, respectively. The mass of the supermassive black hole (SMBH) of PG~1553+113 is currently unavailable, preventing a direct estimation of its Eddington luminosity. For an assumed SMBH mass of $10^{9}\,M_{\odot}$, the corresponding Eddington luminosity is approximately $10^{47}$~erg~s$^{-1}$. Both the electron and proton powers derived from our best-fit model are well below this value, indicating that the proposed two-zone leptohadronic scenario does not require a super-Eddington electron or proton powers.

\section{Discussion}
\label{sec:discussion}
    \subsection{Physical implications and limitations of the proton synchrotron scenario}
    As described in Section~\ref{sec:model} and \ref{sec:fit&result}, we adopt a monochromatic proton distribution to calculate the proton synchrotron emission in order to reproduce the sharp spectral rise of the TeV excess. Both the characteristic proton energy and the lower limit on the Doppler factor of the second emission zone depend on the scattering parameter $\eta$. For a given magnetic field strength, a larger value of $\eta$ would result in a lower characteristic proton Lorentz factor, since $\gamma_{\rm p,c}^{'} \propto (\eta B_{2}^{'})^{-1/2}$. More importantly, since the characteristic proton synchrotron photon energy is inversely proportional to $\eta$, a larger value of $\eta$ would require a correspondingly larger Doppler factor to reproduce the observed TeV excess. For $\eta \gg 1$, the required Doppler factor could become unphysically large, making the proposed proton synchrotron scenario difficult to realize. The adoption of $\eta=1$ in our model therefore represents an optimistic assumption regarding the proton acceleration efficiency. Whether sufficiently strong magnetic turbulence can be sustained at the spatial scales relevant to ultra-high-energy protons in the jet of PG 1553+113 remains uncertain and requires further investigation.
        
    Meanwhile, the physical origin of such a narrow proton distribution remains challenging. One possible mechanism is the formation of a pile-up distribution through the competition between particle acceleration and radiative cooling. Protons can continue to gain energy through acceleration until reaching a characteristic energy at which the acceleration and synchrotron cooling timescales become comparable, potentially leading to an accumulation of particles around this energy. If Bohm-like diffusion can be realized in the jet of PG 1553+113, it may favor the formation of such a proton pile-up distribution. A small value of $\eta$  corresponds to a smaller spatial diffusion coefficient, $\kappa^{'} \sim c \lambda^{'} / 3$, and hence prolongs the diffusive escape timescale. Protons are therefore more likely to remain in the acceleration region long enough to reach the characteristic energy at which the acceleration and synchrotron cooling timescales become comparable. Our best-fit parameters imply $\gamma_{\rm p,c}^{'}\sim10^{10}$, corresponding to a comoving proton energy of $\sim10$~EeV. Such particles are therefore accelerated into the ultra-high-energy regime. For comparison, the suppression of the cosmic-ray spectrum associated with the Greisen--Zatsepin--Kuzmin (GZK) effect is expected to become important at energies above a few tens of EeV for protons, when interactions with cosmic microwave background (CMB) photons lead to efficient energy losses. Although the proton energies inferred in our model remain below the characteristic GZK scale, our results suggest that the relativistic jet of PG~1553+113 may be capable of accelerating protons to ultra-high energies. If these protons can escape from the acceleration region before suffering significant radiative or adiabatic losses, PG~1553+113 could therefore represent a potential acceleration site for ultra-high-energy cosmic rays (UHECRs). However, establishing such a connection would require a self-consistent treatment of particle acceleration, escape, and propagation. Furthermore, the narrow proton energy distribution adopted in our model remains an idealized assumption. The physical formation of a proton pile-up distribution under realistic jet conditions, as well as the connection between particle acceleration in the jet and the observed UHECR population, requires further investigation.

    Hadronic processes other than proton synchrotron emission may also account for the TeV excess. For instance, one-zone leptohadronic models involving p$\gamma$ interactions can provide satisfactory fits to the broadband SEDs of TeV-selected BL Lacs (e.g., \citealt{2022ApJ...925L..19C}) without requiring an additional emission zone. However,  owing to the low radiative efficiency of p$\gamma$ interactions in such models, extremely large proton powers are often required, potentially exceeding the Eddington luminosity by several orders of magnitude. In contrast, the proton synchrotron scenario considered here can reproduce the TeV excess with a proton power well below the Eddington limit, although it requires a highly magnetized emission region and an appropriately narrow proton energy distribution.

    \subsection{Origin of the tentative GeV bump}
    The tentative GeV spectral bump  modeled with the EP component is narrower than the spectral features typically produced by astrophysical radiation processes. This motivates us to consider whether it could arise from more exotic mechanisms. For example, the annihilation of weakly interacting massive particles (WIMPs) may produce a line-like gamma-ray feature at energies corresponding to the rest mass of the DM particle \citep{1988PhRvD..37.3737B}. Such a feature would be broadened by the finite energy resolution of the detector. The differential gamma-ray flux from DM annihilation can be estimated as 
    \begin{equation}
        \frac{dN}{dE} = \frac{1}{4 \pi} \frac{\left \langle \sigma_{\rm v} \right \rangle}{2 m_{\rm \chi}^{2}} \left( \frac{dN}{dE} \right)_{\chi \chi \to \gamma\gamma} \times \mathcal{J}, 
    \end{equation}
    where $\left \langle \sigma_{\rm v} \right \rangle$ is the velocity-averaged annihilation cross-section, $m_{\rm \chi}$ denotes the dark matter (DM) particle mass, $(dN/dE_{\rm \gamma})_{\chi \chi \to \gamma \gamma}$ is the differential photon yield per annihilation. The J-factor, defined as ${\cal J} = \int_{\Delta \Omega} d\Omega \int_{\rm l.o.s} \rho^{2}_{\rm DM}(l, \Omega) dl$, characterizes the contribution of DM particles density distribution $\rho_{\rm DM}$ to the estimated flux.
        
    However, our attempts to reproduce the GeV bump with a WIMP annihilation spectrum show that the observed feature is broader than expected for a DM annihilation line. Moreover, the DM interpretation is further challenged by the required DM density profile. To reproduce the observed flux, the required J-factor of the DM halo associated with PG~1553+113 would need to be comparable to that of the Milky Way despite the much larger distance of the source. Since the J-factor scales approximately with the inverse square of the distance (when the spatial extension of the halo is much smaller than the distance), the DM density of the host galaxy would need to be several orders of magnitude higher than that of the Milky Way assuming a canonical NFW profile \citep{1997ApJ...490..493N}. Such a density enhancement appears difficult to accommodate in a typical galactic halo.

    Other exotic mechanisms, such as electron-positron annihilation, may also produce GeV photons under extreme conditions. However, the resulting spectral shape is typically broader than the observed feature \citep{1996A&A...306...86B}, making this interpretation unlikely. Therefore, we do not favor either WIMPs annihilation or electron-positron annihilation as the origin for the EP component. Furthermore, since the GeV bump has a local significance of only $\sim3.2\sigma$ and does not constitute a firm detection, the feature may simply result from statistical fluctuations in the Fermi-LAT data.

    Nevertheless, if the GeV bump is confirmed by future observations, photon--axion-like particle (ALP) conversion may provide an alternative explanation. Such a process could produce spectral irregularities through photon--ALP mixing in the magnetic fields of the jet or in surrounding environment \citep{2011PhRvD..84j5030D}, and worth further theoretical investigation.

    \subsection{SED fitting without the EP component}
    \label{subsec:w/0_EP}
    As mentioned in Section~\ref{sec:fit&result}, the Doppler factor derived for the first emission zone is considerably larger than those obtained in previous studies of PG 1553+113. For instance, \cite{2012ApJ...752..157Z} reproduced the broadband SED of PG 1553+113 within the one-zone SSC framework with a Doppler factor of $\sim32$ and a variability timescale of $\sim24$~h. Although relatively large, the Doppler factor obtained in our model is not unprecedented, as comparable values have been reported in previous studies of broadband SED modeling of extreme TeV-selected BL Lacs (e.g., \citealt{2014ApJ...782...13A,2018MNRAS.477.4257C}). Nevertheless, given the tentative nature of the GeV spectral bump and the possible influence of the EP component on the inferred physical parameters, we further investigate whether the broadband SED of PG 1553+113 can be reproduced with a more moderate Doppler factor without including the EP component.

\begin{figure}[h!]
        \centering
        \includegraphics[width=\hsize]{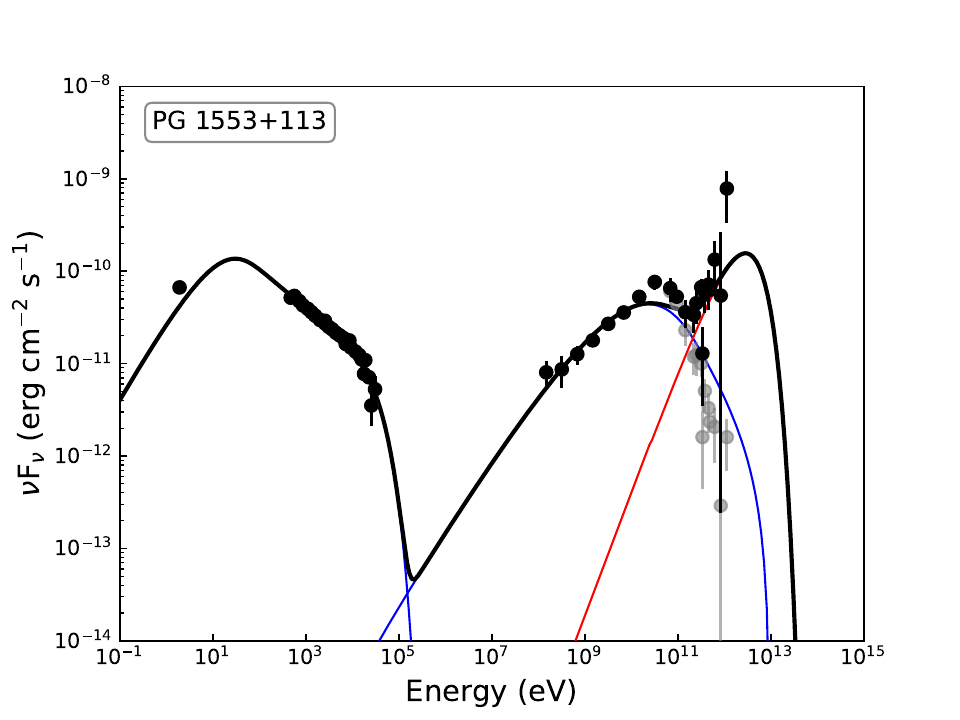}
        \caption{Broadband SED of PG 1553+113 and the corresponding two-zone leptohadronic model obtained without including the EP component. The colors of the data points and emission components are the same as in Figure~\ref{fig:sed}.}  
        \label{fig:sed_w/oEP}
    \end{figure}

\begin{figure}[h!]
        \centering
        \includegraphics[width=\hsize]{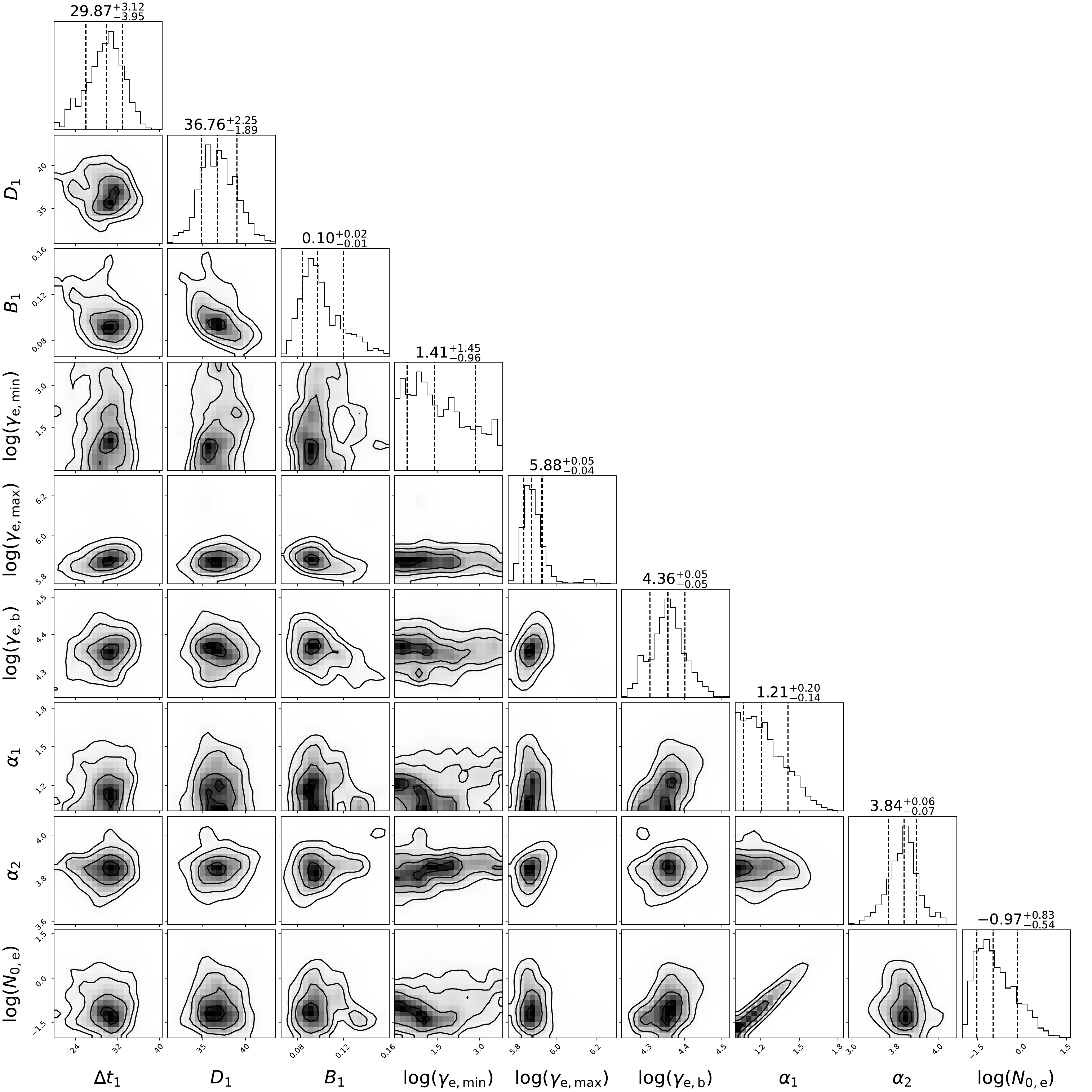}
        \caption{Corner plot showing the posterior distributions of the parameters of the first emission zone obtained from the MCMC analysis without the EP component.}
        \label{fig:mcmc_1_w/oEP}
    \end{figure}

\begin{figure}[h!]
        \centering
        \includegraphics[width=0.45\hsize]{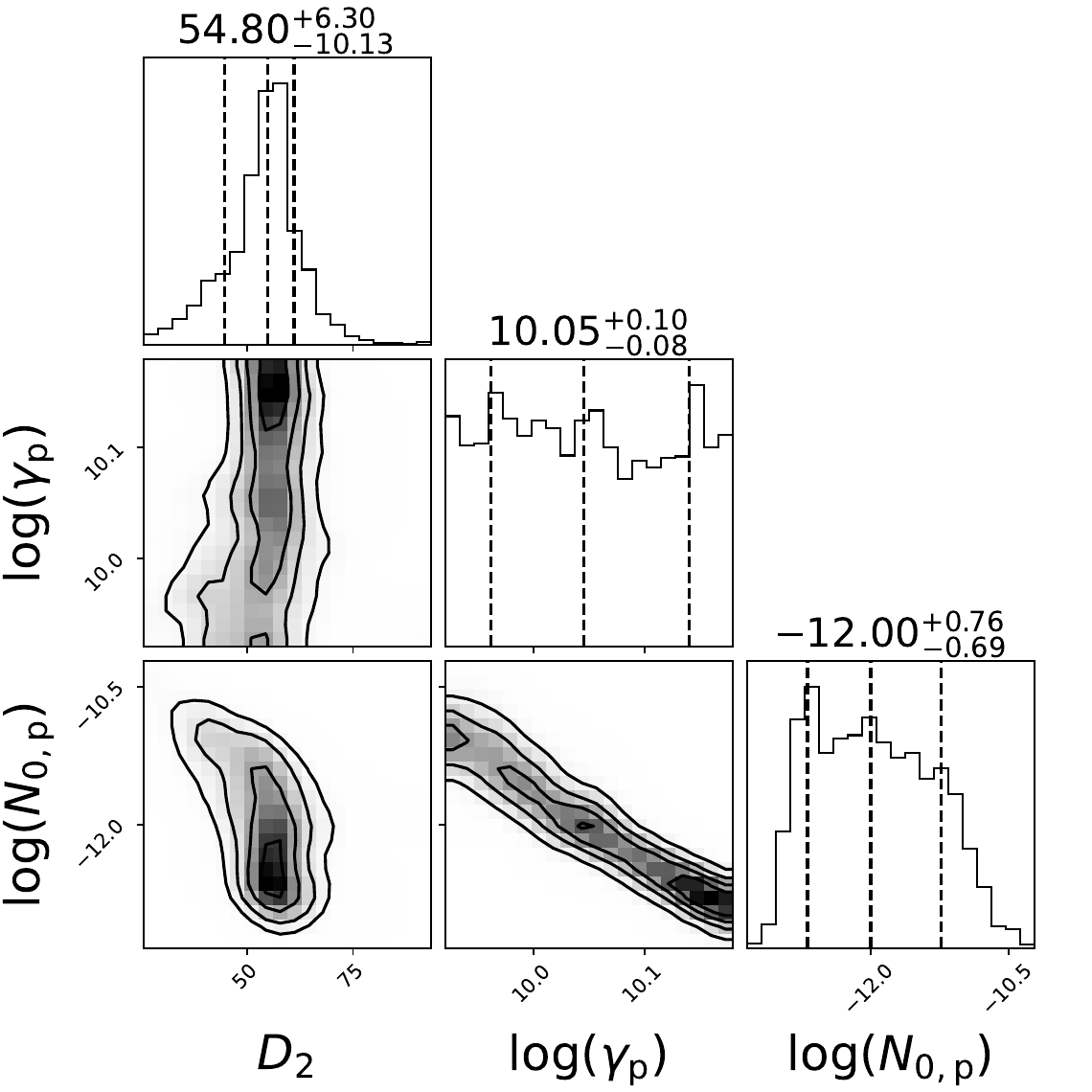}
        \caption{Same as Figure~\ref{fig:mcmc_1_w/oEP}, but for the parameters of the second emission zone.}
        \label{fig:mcmc_2_w/oEP}
    \end{figure}

    To this end, we perform additional MCMC fitting of the broadband SED without including the EP component. With the original parameter ranges, removing the EP component does not necessarily lead to a significantly smaller Doppler factor. However, by relaxing the upper boundary of the variability timescale, we obtain an alternative fitting solution with $\Delta t_1 \sim 29$~h and $\mathcal{D}_1 \sim 36.7$. Although this solution yields a lower likelihood, it provides a reasonable description of the overall broadband SED, as shown in Figure~\ref{fig:sed_w/oEP}. The corresponding physical parameters are summarized in Figure~\ref{fig:mcmc_1_w/oEP} and \ref{fig:mcmc_2_w/oEP}. 

    More importantly, despite the considerable changes in the physical parameters of the first emission zone, the inferred physical parameters of the second emission zone remain largely unchanged. In particular, the TeV excess can still be reproduced by the synchrotron emission of protons narrowly distributed around a characteristic energy of $\sim10$~EeV. Therefore, the main conclusion of this work concerning the proton synchrotron interpretation of the TeV excess is relatively insensitive to the inclusion of the tentative GeV spectral feature.

\section{Summary}
\label{sec:summary}
In this work, we investigate the physical origin of the TeV excess observed in the intrinsic SED of the TeV-selected BL Lac object PG~1553+113. After correcting for EBL absorption, the broadband SED exhibits a hard VHE spectral component extending to $\sim1$~TeV, which exceeds the prediction of a standard one-zone SSC model. We construct a two-zone leptohadronic model to explain the broadband SED, in which electron synchrotron and SSC radiation from the first emission zone account for the low-energy and GeV components, while proton synchrotron radiation from the second zone accounts for the TeV excess. To reproduce the narrow TeV component, we adopt a monochromatic proton energy distribution in the second emission zone. 
    
Using an MCMC procedure to fit the model to the SED data, we find that the broadband SED can be well reproduced within this scenario. The required proton power is $P_{\rm p}\simeq6.2\times10^{42}$~erg~s$^{-1}$, which is well below the Eddington luminosity for an SMBH mass of $10^9\,M_{\odot}$. The main caveat of the model is the physical realization of the narrow proton energy distribution. We suggest that a proton pile-up resulting from the competition between particle acceleration and synchrotron cooling could potentially produce such a distribution, although whether this mechanism can operate under realistic jet conditions requires further theoretical investigation. 
    
In addition, we identify a tentative spectral feature in the broadband SED around $36$~GeV. It can be described with an EP component with a local significance of  $\sim3.2\sigma$. Since the significance is not high, we do not claim a firm detection of the EP component. Its physical origin remains uncertain and may be investigated with future high-quality GeV--TeV observations.

\begin{acknowledgments}
    We thank En-Wei Liang and Xiao-Li Huang for helpful suggestions and discussions. We acknowledge the data and software provided by the Fermi Science Support Center. This work is supported by the National Natural Science Foundation of China (Grant No. 12403056).
\end{acknowledgments}

%
\facilities{Fermi-LAT}

\software{Fermitools \url{https://fermi.gsfc.nasa.gov/ssc/data/analysis/software/}}

\bibliography{references}{}
\bibliographystyle{aasjournalv7.1}



\end{document}